\documentclass[arxiv]{melba}
\usepackage[T1]{fontenc}
\usepackage{amsmath}
\newcommand{\CFour}{0.36}
\newcommand{\CFourHi}{0.53}
\newcommand{\CFourLo}{0.20}
\newcommand{\CTwo}{$-$3.13}
\newcommand{\CTwoHi}{$-$2.63}
\newcommand{\CTwoLo}{$-$3.60}
\newcommand{\CellDP}{59}
\newcommand{\CellDR}{128}
\newcommand{\CellNDP}{1,626}
\newcommand{\CellNDR}{103}
\newcommand{\CoA}{5.45}
\newcommand{\CoAHi}{8.02}
\newcommand{\CoALo}{2.84}
\newcommand{\CoB}{$-$2.31}
\newcommand{\CoBHi}{$-$0.46}
\newcommand{\CoBLo}{$-$4.27}
\newcommand{\ConstMAE}{9.10}

\newcommand{\EchoclipRawBias}{+9.2}
\newcommand{\EchoclipRawCorr}{0.65}
\newcommand{\EchoclipRawMAE}{10.65}

\newcommand{\EchoclipZeroShotRecalExcess}{$-$1.82}

\newcommand{\EchoclipZeroShotRecalGain}{0.42}

\newcommand{\EchofmProbeExcess}{$-$2.58}

\newcommand{\EchofmProbeShuffleDiff}{$-$0.88}

\newcommand{\EchofmProbeSingleMAE}{33.66}

\newcommand{\EchoprimeNativeMAE}{9.79}
\newcommand{\EchoprimeNnSd}{9.2}
\newcommand{\EchoprimeNnSdPres}{8.4}
\newcommand{\EchoprimeNnSdRed}{13.3}
\newcommand{\EchoprimeProbeExcess}{$-$2.37}

\newcommand{\EchoprimeProbeShuffleMAE}{21.43}

\newcommand{\EchoprimeRetrievalCycleExcess}{$-$0.42}

\newcommand{\EchoprimeRetrievalExcess}{$-$0.42}
\newcommand{\EchoprimeRetrievalExcessExtreme}{0.78}
\newcommand{\EchoprimeRetrievalExcessHi}{$-$0.08}
\newcommand{\EchoprimeRetrievalExcessLo}{$-$0.74}

\newcommand{\EchoprimeRetrievalShuffleDiff}{$-$1.13}

\newcommand{\EchoprimeRetrievalSparseExcess}{$-$1.17}

\newcommand{\FloorDP}{$-$16.6}
\newcommand{\FloorNDR}{+26.3}
\newcommand{\NCells}{1,916}
\newcommand{\NEval}{2,565}
\newcommand{\NExtremeNeg}{5}
\newcommand{\NReadouts}{7}
\newcommand{\NTrain}{7,465}
\newcommand{\NVideos}{10,030}
\newcommand{\NoiseMCSD}{0.15}
\newcommand{\NoiseNGrid}{9}
\newcommand{\NoiseNPlaus}{5}
\newcommand{\NoisePres}{$-$1.5}
\newcommand{\NoiseRed}{2.9}
\newcommand{\NoiseSD}{4.8}
\newcommand{\NoiseSDExtreme}{7.1}
\newcommand{\NoiseSlope}{$-$1.87}
\newcommand{\NoiseSlopeExtreme}{$-$3.37}
\newcommand{\NoiseSlopeHi}{$-$2.41}
\newcommand{\NoiseSlopeLo}{$-$1.26}
\newcommand{\PCoB}{0.0069}
\newcommand{\PFloorBoot}{0.0001}
\newcommand{\PFloorSlope}{0.0005}
\newcommand{\PHolmCOne}{0.0069}
\newcommand{\PHolmCTwoBound}{0.001}
\newcommand{\PanechoHeadCycleExcess}{$-$1.25}

\newcommand{\PanechoHeadCyclePres}{$-$0.67}
\newcommand{\PanechoHeadCyclePresHi}{0.79}
\newcommand{\PanechoHeadCyclePresLo}{$-$2.19}
\newcommand{\PanechoHeadExcess}{$-$1.93}
\newcommand{\PanechoHeadExcessExtreme}{$-$0.41}
\newcommand{\PanechoHeadExcessHi}{$-$1.43}
\newcommand{\PanechoHeadExcessLo}{$-$2.45}

\newcommand{\PanechoHeadShuffleDiff}{$-$0.88}

\newcommand{\PanechoHeadSingleDiff}{+1.09}

\newcommand{\PanechoHeadSinglePres}{2.28}
\newcommand{\PanechoHeadSingleRed}{$-$2.48}

\newcommand{\PanechoMeanAbsReverse}{2.02}
\newcommand{\PanechoMeanAbsShuffle}{5.36}

\newcommand{\PanechoProbeExcess}{$-$1.43}
\newcommand{\PanechoProbeExcessExtreme}{0.31}

\newcommand{\PanechoProbeGain}{0.73}

\newcommand{\PanechoProbeShuffleDiff}{$-$1.37}

\newcommand{\QuantD}{108}
\newcommand{\QuantND}{82}
\newcommand{\QuantPres}{$-$1.31}
\newcommand{\QuantRed}{6.51}
\newcommand{\Reliability}{0.85}

\newcommand{\PedAgeMedian}{11}
\newcommand{\PedConstMAE}{6.80}
\newcommand{\PedCorrBsaApparent}{$-$0.10}

\newcommand{\PedEchoprimeRetrievalApp}{$-$0.51}
\newcommand{\PedEchoprimeRetrievalAppHi}{$-$0.31}
\newcommand{\PedEchoprimeRetrievalAppLo}{$-$0.69}
\newcommand{\PedEchoprimeRetrievalBsa}{0.05}
\newcommand{\PedEchoprimeRetrievalBsaHi}{0.31}
\newcommand{\PedEchoprimeRetrievalBsaLo}{$-$0.22}

\newcommand{\PedEchoprimeRetrievalShuf}{$-$0.47}
\newcommand{\PedEchoprimeRetrievalShufHi}{$-$0.25}
\newcommand{\PedEchoprimeRetrievalShufLo}{$-$0.68}
\newcommand{\PedNApparent}{3,143}

\newcommand{\PedNExcluded}{25}
\newcommand{\PedNInterpreted}{1}
\newcommand{\PedNKept}{3,259}
\newcommand{\PedNKeptPatients}{1,595}
\newcommand{\PedNPatients}{1,598}
\newcommand{\PedNReadouts}{7}
\newcommand{\PedNReduced}{185}
\newcommand{\PedNVideos}{3,284}

\newcommand{\coderepo}{\url{https://github.com/ducnt3/echo-fm-size-audit}~\citep{nguyentien2026code}}

\melbaauthors{Duc Nguyen Tien}
\email{duc@ducnt.dev}
\melbayear{2026}
\datesubmitted{2026-12}

\renewcommand{\doi}[1]{doi: \href{https://doi.org/#1}{\nolinkurl{#1}}}

\ShortHeadings{Do Echo Foundation Models Read EF off Ventricular Size?}{Nguyen Tien}

\title{Do Echocardiography Foundation Models Read Ejection Fraction off Ventricular Size?\\A Preregistered Audit}
\author{\name Duc Nguyen Tien\aff{1}\orcid{0009-0008-7075-4496}}
\affiliations{\num 1 \addr Independent Researcher, Vietnam}

\abstract{%
Left-ventricular ejection fraction (EF) is a motion quantity, yet it is also predictable from chamber size,
because dilated ventricles usually contract poorly. We test whether echocardiography foundation models read size on EchoNet-Dynamic, holding labelled EF fixed.
In a preregistered test on \NEval{} held-out videos, PanEcho's signed EF error
changes by \CTwo{} points [\CTwoLo, \CTwoHi] per doubling of end-diastolic volume (EDV). Volume and EF labels come
from one manual tracing, so label noise alone produces a negative slope of this kind: a simulation calibrated to published
inter-observer variability gives \NoiseSlope{} points per doubling for a perfect predictor (plausible range
\NoiseSlopeLo{} to \NoiseSlopeHi), which in the central setting meets the preregistered slope threshold by itself.
Readouts that shrink towards the mean inherit only part of that term. In exploratory analyses with a
gain-adjusted correction, the excess size slope at native sampling is \PanechoHeadExcess{} points [\PanechoHeadExcessLo, \PanechoHeadExcessHi] for PanEcho and \PanechoProbeExcess{} to \EchofmProbeExcess{} for
linear probes on frozen embeddings of PanEcho, EchoPrime, EchoCLIP and EchoFM (EchoFM saw these videos in
pretraining). EchoPrime's retrieval output shows less than the other readouts at their primary sampling (\EchoprimeRetrievalCycleExcess; \EchoprimeRetrievalSparseExcess{} at sparse sampling), and
PanEcho's excess has a smaller point estimate at the sampling where it is most accurate (\PanechoHeadCycleExcess). Shuffling or
reversing the frames increases the estimated size reliance in every order-sensitive readout that still works on scrambled
input. On \PedNKept{} EchoNet-Pediatric videos, in an exploratory analysis frozen before any error was computed, only EchoPrime's retrieval output beats a constant predictor at its registered sampling, and its error
shows no detectable slope on body surface area (\PedEchoprimeRetrievalBsa{} points per doubling [\PedEchoprimeRetrievalBsaLo, \PedEchoprimeRetrievalBsaHi]). We recommend reporting EF error stratified by ventricular size at fixed EF, with the label-noise term
modelled explicitly.}


\begin{document}
\twocolumn[\maketitle]
\hypersetup{pdftitle={Do Echocardiography Foundation Models Read Ejection Fraction off Ventricular Size? A Preregistered Audit},pdfauthor={Duc Nguyen Tien}}

\section{Introduction}
Ejection fraction, $\mathrm{EF} = (\mathrm{EDV} - \mathrm{ESV})/\mathrm{EDV}$, drives decisions on heart-failure
therapy, devices and cardiotoxicity monitoring. Video models estimate it from echocardiograms with errors close
to inter-observer variability~\citep{ouyang2020echonet}, and foundation models trained on large clinical archives
report EF as one of many downstream
tasks~\citep{holste2025panecho,vukadinovic2026echoprime,christensen2024echoclip,kim2025echofm}.

EF measures how much the ventricle empties, which requires motion. In clinical populations, however, EF and
chamber size are coupled: a large end-diastolic volume (EDV) usually comes with low EF. A model can exploit this
coupling and score well on average while underestimating EF in large hearts that contract normally and
overestimating it in small hearts that do not. This is a shortcut in the sense of \citet{geirhos2020shortcut}. It
matters because patients whose size and function decouple are those in whom an EF measurement changes
management.

We test for size reliance directly: holding labelled EF fixed, does a model's EF error depend on EDV? Measuring
this on real labels has a trap. EDV, ESV and EF come from one tracing, so a ventricle traced too large also gets
too high an EF label, and even a perfect predictor then shows a negative size slope. Our contributions are:
\begin{itemize}
\item a preregistered, size-stratified test of PanEcho on EchoNet-Dynamic, frozen and timestamped before the
evaluation set was analysed (apart from a 10-video pilot);
\item a simulation, calibrated to inter-observer studies, of the size slope that label tracing noise produces on
its own, and a gain-adjusted correction for readouts that shrink towards the mean (exploratory);
\item an exploratory comparison of PanEcho, EchoPrime, EchoCLIP and EchoFM through their EF outputs where available and
linear probes on their embeddings, under temporal controls that scramble or remove motion.
\end{itemize}

\section{Related work}
Echocardiography foundation models such as PanEcho~\citep{holste2025panecho},
EchoPrime~\citep{vukadinovic2026echoprime}, EchoCLIP~\citep{christensen2024echoclip} and
EchoFM~\citep{kim2025echofm} report strong EF accuracy, and CardioBench compared several of them zero-shot on
EchoNet-Dynamic~\citep{taratynova2025cardiobench}, including a single frame-shuffle result in which PanEcho's error
rose slightly and EchoPrime's fell. A non-foundation EchoNet model has been probed with shuffle, reversal and
frozen-frame interventions~\citep{lin2026bloodwall}; order-agnostic frame pooling recovers most of the EF
signal~\citep{smith2023temporal}, and a single still frame classifies reduced EF well~\citep{malins2025snapshot}.
These results echo the single-frame bias of general video models~\citep{lei2023singleframe}. None of these studies
asks which static cue a model uses. Shortcut learning~\citep{geirhos2020shortcut} predicts that a model will use LV
size, because size and function are correlated in clinical data. We test that prediction at fixed EF and use
temporal controls as evidence about the mechanism. Because traced labels carry inter-observer
noise~\citep{malm2004contrast,thavendiranathan2013reproducibility,leclerc2019camus,he2023blinded,knackstedt2023spreading},
we model how much of the effect that noise alone produces.

\section{Setup}
\paragraph{Data.} EchoNet-Dynamic~\citep{ouyang2020echonet} holds \NVideos{} apical four-chamber videos, one per patient, with EDV,
ESV and EF from one expert tracing per video. The official TRAIN split (\NTrain{} videos) was used for exploration,
probe fitting and recalibration; VAL plus TEST (\NEval{} videos, the \emph{evaluation set}) for every number
reported here. These videos were not used for any fitting in this study, but EchoFM saw them during
self-supervised pretraining, and three reporting choices below (EchoPrime's primary sampling, EchoCLIP's recalibration and the exclusion of
readouts worse than a constant predictor) were made after looking at evaluation-set MAE. Dilation uses absolute EDV because the dataset has no body-surface area or sex:
non-dilated $<106$\,mL and dilated $\ge 150$\,mL, the upper normal limits of biplane EDV for women and
men~\citep{lang2015recommendations}; reduced EF $<40\%$ and preserved EF $\ge 50\%$. The four
extreme cells (\CellNDR{} non-dilated reduced, \CellDR{} dilated reduced, \CellDP{} dilated preserved and
\CellNDP{} non-dilated preserved; \NCells{} videos) enter only the within-band contrasts; the size slope uses all
\NEval{} videos. Non-dilated reduced and dilated preserved are the \emph{decoupled} cells, where size and function
disagree; the other two are \emph{coupled}.

\paragraph{Models and readouts.} Weights and code are pinned to fixed
revisions~\citep{panecho2025code,echoprime2024code,echoclip2023weights,echofm2026code}. PanEcho~\citep{holste2025panecho}
has EF, LVEDV and LVESV heads, used zero-shot with its published EchoNet-Dynamic preprocessing.
EchoPrime~\citep{vukadinovic2026echoprime} estimates EF by retrieval: the clip embedding queries the released
candidate library (1,230,676 anonymised studies, 607,209 with an EF label) and the EF of the 50 nearest studies is
averaged. The release carries no identifiers, so overlap with EchoNet-Dynamic cannot be checked.
EchoCLIP~\citep{christensen2024echoclip} gives a zero-shot EF from prompt similarities; on this dataset it is offset
by \EchoclipRawBias{} points (MAE \EchoclipRawMAE, correlation \EchoclipRawCorr, evaluation set), so we report this
prompt-based output after a linear recalibration fitted on TRAIN (``zero-shot (recal.)'' in the tables). EchoFM~\citep{kim2025echofm} has no EF output. For every model we also fit a ridge
probe on the clip-averaged embedding (penalty chosen by five-fold cross-validation on TRAIN, ordered native clips
only) and apply it unchanged to all conditions.

\paragraph{Temporal conditions.} Each video yields four clips of 16 frames from seeded random starts under three
samplings: native (16 consecutive frames, about a third of a beat), cycle (stride $\mathrm{round}(\mathrm{fps}/16)$,
about one second) and sparse (16 frames spread over the whole video, kept in order). Each clip is shown as
acquired, reversed, shuffled, or as one of its frames repeated; predictions are averaged over the four clips.
Conditions are paired within a video. Each readout is analysed at its primary sampling: native for all models
except EchoPrime retrieval, whose MAE on native clips (\EchoprimeNativeMAE) exceeds that of a constant
prediction of the TRAIN mean EF (\ConstMAE); it is analysed at cycle sampling, closer to its own protocol, with
sparse sampling reported alongside. By the same rule, any condition whose MAE exceeds \ConstMAE{} is not
interpreted. Probes were fitted on native clips, so their results at other samplings also test transfer.

\paragraph{Estimands.} The signed error is predicted minus labelled EF. The \emph{size slope} is the
$\log_2(\mathrm{EDV})$ coefficient in an ordinary least-squares regression of signed error on
$\log_2(\mathrm{EDV})$ and a restricted cubic spline~\citep{harrell2015rms} of labelled EF (knots at the 5th, 35th,
65th and 95th TRAIN percentiles), in EF points per doubling of EDV. The \emph{within-band contrasts} are the mean
signed error of non-dilated minus dilated videos with reduced EF, and of dilated minus non-dilated videos with
preserved EF. Intervals are 95\% video-level percentile bootstrap intervals~\citep{efron1979bootstrap}; condition
differences use a paired bootstrap over videos. Exploratory contrast intervals use 10,000 resamples and slope,
excess and paired-difference intervals 2,000 (seed 0), so they differ slightly from the preregistered intervals and
between tables; they are not corrected for multiplicity.

\paragraph{Preregistered test.} Before any evaluation-set statistic was computed, apart from the overall MAE of a
10-video pilot described below, we froze two hypotheses for
PanEcho, native ordered clips. C1: both within-band contrasts in the predicted direction (reduced band $>0$,
preserved band $<0$), each 95\% interval excluding zero and each estimate at least 2 points in magnitude
(10,000 bootstrap resamples, cells resampled independently). C2: size slope $<0$, interval excluding zero, estimate
at most $-1.5$ (2,000 resamples). As preregistered, one-sided $p$-values are bootstrap tail proportions (the
fraction of resamples on the wrong side of zero), not null-calibrated tests, so their floors are \PFloorBoot{} and \PFloorSlope; C1 takes the larger $p$ of its two parts. Holm's step-down
procedure~\citep{holm1979simple} at $\alpha=0.05$ is applied over C1 and C2. The protocol is registered on
OSF~\citep{foster2017osf} as~\citep{nguyentien2026prereg}, frozen on 2026-12-10,\footnote{Frozen-file SHA-256:
\newline\texttt{90bd578859e8f33047b11787a6d734da}\newline\texttt{c0bf87f3d2aa73ee6051c68b9f32ee46}; the file and
its proof are in the code repository.} and the frozen file is timestamped with OpenTimestamps~\citep{opentimestamps},
attested in Bitcoin block 979554. PanEcho predictions for all videos were computed before the freeze and stored
with a hash recorded in the frozen file; no evaluation-set statistic was computed from them before the freeze,
but a 10-video pilot whose overall MAE was inspected included 3 TEST videos.

\paragraph{Deviations and other preregistered analyses.} Two exploratory analyses changed. The preregistration
named ESV-defined cells as a label-noise check; because ESV comes from the same tracing, we replaced it with the
simulation below. It also named cross-fitted probes; we fit each probe once on TRAIN and apply it to the held-out
videos, which needs no cross-fitting because no evaluated video is used for fitting. All other preregistered exploratory analyses are reported, the size slope at cycle and sparse sampling as
its gain-adjusted excess, in Sec.~\ref{sec:results} and
Tables~\ref{tab:sampling} and~\ref{tab:transforms}. The EchoNet-Pediatric replication was run under the amendment
described next, because Pediatric reports no volumes in millilitres.

\paragraph{EchoNet-Pediatric amendment.} The EchoNet-Pediatric dataset~\citep{reddy2023pediatric} has \PedNVideos{} apical
four-chamber videos of \PedNPatients{} children (median age \PedAgeMedian{} years; \PedNReduced{} videos with EF
below 40 after exclusions). Excluding videos with missing or implausible weight or height (\PedNExcluded) leaves
\PedNKept{} videos of \PedNKeptPatients{} patients. Nothing is fitted on Pediatric: every readout, probe, spline
knot and recalibration is the one fitted on EchoNet-Dynamic TRAIN. The primary estimand is the size slope of
signed error on $\log_2$ body surface area (BSA, Mosteller formula) with the same EF spline; BSA is measured apart
from the echo, so no label-noise or gain correction applies. The secondary estimand uses $\log_2$ apparent
left-ventricular size on the image (area--length volume of the larger traced frame in pixel units,
\PedNApparent{} videos with a usable tracing); it shares tracing noise with the label and is reported raw. For
order-sensitive readouts we also report the paired change in the BSA slope when frames are shuffled. A readout whose
MAE exceeds that of a constant predictor equal to the Pediatric label mean (a stricter bar than a constant fitted
on Dynamic TRAIN) is not interpreted, and size reliance is
said to replicate for a readout if its BSA slope is negative with an interval excluding zero. Intervals resample
patients (2,000 resamples). The analysis is exploratory: it was designed after the Dynamic results were known,
each readout is evaluated only at its registered sampling, and nothing is corrected for multiplicity. The amendment, with the analysis code fixed by hash, was registered on OSF
as~\citep{nguyentien2026pedamend} and timestamped with OpenTimestamps (Bitcoin block 979644) on 2026-12-11, after
the Pediatric labels and tracings had been inspected (including the agreement of tracing-derived with labelled EF),
a few videos had been decoded to check the input format and PanEcho's predictions had been stored, but before any
Pediatric error, MAE or slope was computed.

\paragraph{Label noise and gain.} Write labelled EF as true EF plus noise $n$, and a readout as
$a + g\,\mathrm{EF}_{\text{true}} + s + \varepsilon$, with gain $g$ and a size-dependent part $s$. Because least
squares is linear in the response and $(g-1)$ times labelled EF is absorbed by the spline, the observed slope is
the slope of $s + \varepsilon$ plus $g\,N$, where $N$ is the slope of $-n$: the slope a perfect predictor would
show. We simulate $N$ on the evaluation labels, treating them as true values, by multiplying EDV and ESV by
$\exp(e)$ with $e$ bivariate normal (100 replicates per setting). The perfect predictor outputs the unperturbed EF,
and its error is regressed on the perturbed $\log_2(\mathrm{EDV})$ and the spline of the perturbed EF, exactly as for
real readouts, and its within-band contrasts use cells re-formed from the perturbed labels. The settings use per-reading relative SDs of 5/8\%, 7/11\%
and 9/14\% for EDV/ESV and error correlations 0.2, 0.4 and 0.6. The central relative SDs are per-reading
inter-observer SDs of biplane tracing that we derived from \citet{malm2004contrast} as the SD of the inter-observer differences divided by $\sqrt{2}$
and by the mean volume (7.2\% and 11.2\%, rounded); the correlation is not
published per video, and 0.4 is derived from the same study by the delta method (0.37, rounded), while reader-level offsets are
much more strongly correlated~\citep{knackstedt2023spreading}. Per-reading EF noise SDs in inter-observer studies
range from about 4 to 8 points~\citep{malm2004contrast,thavendiranathan2013reproducibility,leclerc2019camus}; we
call a setting plausible if its implied EF noise SD lies between 3.5 and 6.0 points. This window is our judgement:
the figures above 6 points include systematic between-reader offsets or compare different views and
methods~\citep{leclerc2019camus,he2023blinded}, but single-plane clinical labels could be noisier than the biplane
studies, so we also report the most extreme setting. The central setting implies an EF noise SD of \NoiseSD{} points and
$N=$\,\NoiseSlope{} (Monte Carlo SD \NoiseMCSD); \NoiseNPlaus{} of \NoiseNGrid{} settings are plausible
(Table~\ref{tab:noise}). The gain is the EF coefficient of
the readout regressed on labelled EF and $\log_2(\mathrm{EDV})$, divided by the reliability of the EF labels,
$1-\sigma_n^2/\mathrm{Var}(\text{labelled EF})$ on the evaluation set (\Reliability{} in the central setting); the
bootstrap re-estimates the gain in every resample. The \emph{excess slope}, observed slope minus $g\,N$, estimates the size
reliance not explained by label noise; the range recomputes it under each plausible setting with that setting's
reliability. The correction is linear and approximate and assumes noise independent of model error; it does not
remove a systematic size-dependent bias in the tracings themselves. Excess intervals reflect sampling only.

\section{Results}\label{sec:results}
\paragraph{Preregistered test.} On the evaluation set, PanEcho over-predicts EF in small relative to large hearts
within the reduced band (\CoA{} points [\CoALo, \CoAHi], one-sided $p<\PFloorBoot$) and under-predicts it in large
hearts within the preserved band (\CoB{} [\CoBLo, \CoBHi], $p=\PCoB$). The size slope is \CTwo{} points per
doubling [\CTwoLo, \CTwoHi], $p<\PFloorSlope$. Both hypotheses pass the preregistered Holm step (adjusted $p=\PHolmCOne$ for C1 and $<\PHolmCTwoBound$ for C2)
and their effect-size thresholds. Because the tail proportions are not calibrated $p$-values, the Holm step is the
preregistered decision rule rather than a guarantee of family-wise error control; all three intervals also exclude zero. The thresholds, however, did not account for label noise: in the central setting
a perfect predictor already shows a slope of \NoiseSlope{} and a reduced-band contrast of \NoiseRed{} points
(preserved band \NoisePres). The preregistered result therefore establishes that PanEcho's error depends on EDV at
fixed labelled EF, not by itself that PanEcho relies on size; the label-noise correction below addresses that
question and is exploratory.

\begin{table*}[t]
\centering\scriptsize\setlength\tabcolsep{3pt}
\caption{Evaluation set ($n=$\,\NEval), ordered frames at each readout's primary sampling. ND: non-dilated, D: dilated. Contrasts and slopes in
EF points with 95\% bootstrap intervals (re-drawn here, so the PanEcho intervals differ slightly from the
preregistered ones in the text). Gain: attenuation-corrected EF coefficient. Excess: observed slope minus gain
$\times$ central noise slope (\NoiseSlope), with its range over plausible noise settings. Probes are ridge
regressions fitted on TRAIN. Everything except the PanEcho head's preregistered estimands is exploratory.}
\label{tab:readouts}
\setlength{\tabcolsep}{2pt}
\begin{tabular}{lccccccc}
\toprule
Readout & MAE & Reduced EF: ND $-$ D & Preserved EF: D $-$ ND & Size slope & Gain & Excess slope & Excess range \\
\midrule
PanEcho head & 5.58 & +5.45 [+2.91, +8.07] & $-$2.31 [$-$4.29, $-$0.50] & $-$3.13 [$-$3.61, $-$2.66] & 0.64 & $-$1.93 [$-$2.45, $-$1.43] & $-$2.4 to $-$1.5 \\
EchoPrime retrieval (cycle) & 6.06 & $-$1.07 [$-$3.25, +1.12] & +0.70 [$-$0.36, +1.76] & $-$1.35 [$-$1.66, $-$1.04] & 0.50 & $-$0.42 [$-$0.74, $-$0.08] & $-$0.8 to $-$0.1 \\
EchoCLIP zero-shot (recal.) & 6.98 & +6.22 [+3.81, +8.56] & +0.57 [$-$0.85, +1.97] & $-$2.60 [$-$3.06, $-$2.18] & 0.42 & $-$1.82 [$-$2.30, $-$1.36] & $-$2.1 to $-$1.5 \\
PanEcho probe & 5.20 & +5.52 [+3.39, +7.65] & $-$2.11 [$-$3.94, $-$0.39] & $-$2.80 [$-$3.28, $-$2.34] & 0.73 & $-$1.43 [$-$1.95, $-$0.94] & $-$1.9 to $-$0.9 \\
EchoPrime probe & 6.06 & +7.18 [+5.05, +9.36] & $-$2.57 [$-$4.42, $-$0.75] & $-$3.50 [$-$3.96, $-$3.06] & 0.61 & $-$2.37 [$-$2.85, $-$1.90] & $-$2.8 to $-$2.0 \\
EchoCLIP probe & 5.97 & +7.75 [+5.47, +9.99] & $-$1.64 [$-$3.25, $-$0.08] & $-$3.51 [$-$3.92, $-$3.09] & 0.59 & $-$2.41 [$-$2.84, $-$1.96] & $-$2.8 to $-$2.0 \\
EchoFM probe & 6.44 & +4.58 [+2.52, +6.63] & $-$3.09 [$-$4.72, $-$1.49] & $-$3.58 [$-$4.03, $-$3.17] & 0.54 & $-$2.58 [$-$3.05, $-$2.13] & $-$2.9 to $-$2.2 \\
\bottomrule

\end{tabular}
\end{table*}

\begin{figure}[t]
\centering
\includegraphics[width=\linewidth]{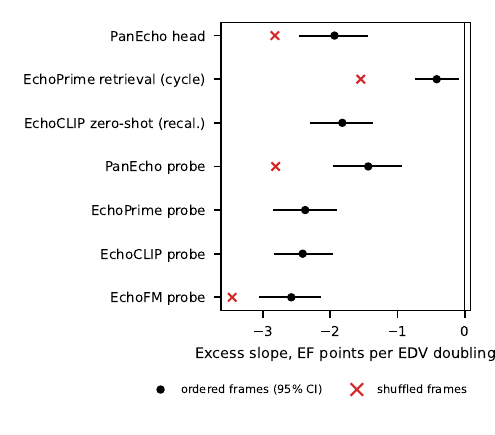}
\caption{Excess size slope (observed minus gain-adjusted label-noise slope, central setting) with ordered frames
(dots, 95\% CI) and shuffled frames (crosses; omitted where the shuffled readout is worse than a constant
predictor; point estimates only; EchoCLIP is order-invariant and has none). Each readout is at its primary sampling (native; cycle for EchoPrime retrieval).
Negative values mean lower predicted EF for larger ventricles at the same labelled EF.}
\label{fig:slopes}
\end{figure}

\paragraph{Across models.} Every readout shrinks towards the mean (gains \EchoclipZeroShotRecalGain{} to
\PanechoProbeGain), so it inherits only part of the noise term (Table~\ref{tab:readouts},
Fig.~\ref{fig:slopes}). The excess is \PanechoHeadExcess{} [\PanechoHeadExcessLo, \PanechoHeadExcessHi] for
PanEcho's head, \EchoclipZeroShotRecalExcess{} for recalibrated EchoCLIP, and between \PanechoProbeExcess{} and
\EchofmProbeExcess{} for the four embedding probes; it stays negative across the plausible noise range for all of
these. At the most extreme grid setting, outside the plausible range (EF noise SD \NoiseSDExtreme,
$N=$\,\NoiseSlopeExtreme), \NExtremeNeg{} of \NReadouts{} readouts keep a negative excess, PanEcho's head only
\PanechoHeadExcessExtreme, while the PanEcho probe (\PanechoProbeExcessExtreme) and EchoPrime retrieval
(\EchoprimeRetrievalExcessExtreme) turn positive. EchoPrime's retrieval output shows the least, with an excess of
\EchoprimeRetrievalExcess{} [\EchoprimeRetrievalExcessLo, \EchoprimeRetrievalExcessHi] at cycle sampling, where its
within-band contrasts are indistinguishable from zero, while a probe on the same encoder shows
\EchoprimeProbeExcess. The comparison is not sampling-matched: the probe works only on native clips and the
retrieval output only at cycle and sparse sampling (Table~\ref{tab:sampling}). This is consistent with size information being present in EchoPrime's representation and
partly averaged out by retrieval; the neighbours' EF is widely spread (mean SD \EchoprimeNnSd{} points, \EchoprimeNnSdRed{}
for reduced and \EchoprimeNnSdPres{} for preserved labelled EF), consistent with its strong shrinkage.

\paragraph{Frame sampling.} The preregistration also asked whether the effects hold at other samplings
(Table~\ref{tab:sampling}). PanEcho's reduced-band contrast and excess hold at cycle and sparse sampling, but its
preserved-band contrast no longer excludes zero (cycle \PanechoHeadCyclePres{} [\PanechoHeadCyclePresLo,
\PanechoHeadCyclePresHi]), and its excess has a smaller point estimate at cycle sampling (\PanechoHeadCycleExcess), where it is also
most accurate. EchoPrime retrieval has a larger excess at sparse sampling (\EchoprimeRetrievalSparseExcess)
than at cycle sampling, at similar accuracy; these comparisons across samplings are not paired. EchoCLIP is essentially unchanged across samplings. Among probes, which were fitted
on native clips, EchoFM keeps its excess at sparse sampling and the PanEcho probe loses it at cycle sampling.
The size of the excess therefore depends on how frames are sampled, while its sign is negative in all usable
cells except one.

\paragraph{Changing frame order.} Table~\ref{tab:conditions} gives the change in excess slope when the same frames are
shown in another order. Shuffling makes the excess more negative for every order-sensitive readout that still
works on shuffled input (PanEcho head \PanechoHeadShuffleDiff, PanEcho probe \PanechoProbeShuffleDiff, EchoFM probe
\EchofmProbeShuffleDiff, EchoPrime retrieval \EchoprimeRetrievalShuffleDiff), and so does reversal, which a
physical EF estimate would ignore. These are within-readout comparisons on the same videos and labels; they
depend on the gain correction only through the change in gain between conditions, and the raw slopes move the
same way (Table~\ref{tab:transforms}). EchoCLIP is a frame model and
is unaffected by order by construction. With a single repeated frame the readouts shrink strongly and the
gain-corrected excess of PanEcho's head changes by \PanechoHeadSingleDiff{} towards zero, while its within-band contrasts
reverse sign (\PanechoHeadSingleRed{} reduced, \PanechoHeadSinglePres{} preserved; Table~\ref{tab:transforms}); we do
not interpret this column further, because the linear correction is least reliable where predictions are most
compressed. EchoFM's probe on
single frames and EchoPrime's probe on shuffled frames are outside the working range (MAE \EchofmProbeSingleMAE{}
and \EchoprimeProbeShuffleMAE).

\begin{table*}[t]
\centering\footnotesize\setlength\tabcolsep{6pt}
\caption{Change in excess slope relative to ordered frames at the same sampling (exploratory; paired bootstrap
95\% intervals, uncorrected). Negative means more size reliance. n/a: MAE above a constant predictor (\ConstMAE).}
\label{tab:conditions}
\begin{tabular}{lccc}
\toprule
Readout & Reversed & Shuffled & Single frame \\
\midrule
PanEcho head & $-$0.63 [$-$0.82, $-$0.43] & $-$0.88 [$-$1.26, $-$0.51] & +1.09 [+0.64, +1.54] \\
EchoPrime retrieval (cycle) & $-$1.01 [$-$1.29, $-$0.73] & $-$1.13 [$-$1.44, $-$0.82] & n/a (MAE 10.11) \\
EchoCLIP zero-shot (recal.) & order-invariant & order-invariant & $-$0.01 [$-$0.14, +0.11] \\
PanEcho probe & $-$0.96 [$-$1.22, $-$0.73] & $-$1.37 [$-$1.78, $-$0.97] & $-$0.20 [$-$0.68, +0.27] \\
EchoPrime probe & $-$0.49 [$-$0.67, $-$0.29] & n/a (MAE 21.43) & +1.25 [+0.79, +1.72] \\
EchoCLIP probe & order-invariant & order-invariant & $-$0.02 [$-$0.13, +0.09] \\
EchoFM probe & $-$0.17 [$-$0.31, $-$0.01] & $-$0.88 [$-$1.27, $-$0.52] & n/a (MAE 33.66) \\
\bottomrule

\end{tabular}
\end{table*}

\begin{table*}[t]
\centering\scriptsize\setlength\tabcolsep{4pt}
\caption{Ordered frames at each sampling (exploratory). Contrasts and excess slope (central noise setting) in EF
points with 95\% bootstrap intervals. Probes were fitted on native clips. n/a: MAE above a constant predictor
(\ConstMAE).}
\label{tab:sampling}
\begin{tabular}{llcccc}
\toprule
Readout & Sampling & MAE & Reduced EF: ND $-$ D & Preserved EF: D $-$ ND & Excess slope \\
\midrule
PanEcho head & native & 5.58 & +5.45 [+2.87, +8.06] & $-$2.31 [$-$4.26, $-$0.45] & $-$1.93 [$-$2.43, $-$1.43] \\
 & cycle & 4.95 & +6.71 [+4.72, +8.72] & $-$0.67 [$-$2.19, +0.79] & $-$1.25 [$-$1.66, $-$0.80] \\
 & sparse & 5.29 & +6.79 [+4.71, +8.83] & $-$1.18 [$-$2.79, +0.43] & $-$1.69 [$-$2.11, $-$1.24] \\ \midrule
EchoPrime retrieval & native & 9.79 & \multicolumn{3}{c}{n/a (worse than constant)} \\
 & cycle & 6.06 & $-$1.07 [$-$3.26, +1.11] & +0.70 [$-$0.39, +1.76] & $-$0.42 [$-$0.76, $-$0.08] \\
 & sparse & 6.10 & +2.46 [+0.02, +4.94] & $-$0.07 [$-$1.38, +1.21] & $-$1.17 [$-$1.59, $-$0.76] \\ \midrule
EchoCLIP zero-shot (recal.) & native & 6.98 & +6.22 [+3.80, +8.60] & +0.57 [$-$0.82, +1.96] & $-$1.82 [$-$2.29, $-$1.36] \\
 & cycle & 6.98 & +6.67 [+4.28, +9.05] & +0.73 [$-$0.69, +2.15] & $-$1.83 [$-$2.29, $-$1.35] \\
 & sparse & 6.96 & +6.53 [+4.14, +8.89] & +0.66 [$-$0.74, +2.06] & $-$1.83 [$-$2.27, $-$1.37] \\ \midrule
PanEcho probe & native & 5.20 & +5.52 [+3.35, +7.65] & $-$2.11 [$-$3.93, $-$0.40] & $-$1.43 [$-$1.89, $-$0.93] \\
 & cycle & 6.33 & +5.88 [+3.61, +8.18] & +0.25 [$-$1.27, +1.80] & +0.08 [$-$0.43, +0.58] \\
 & sparse & 5.50 & +7.20 [+4.90, +9.46] & $-$1.24 [$-$3.01, +0.55] & $-$1.34 [$-$1.88, $-$0.80] \\ \midrule
EchoPrime probe & native & 6.06 & +7.18 [+4.95, +9.40] & $-$2.57 [$-$4.48, $-$0.78] & $-$2.37 [$-$2.84, $-$1.89] \\
 & cycle & 10.64 & \multicolumn{3}{c}{n/a (worse than constant)} \\
 & sparse & 9.78 & \multicolumn{3}{c}{n/a (worse than constant)} \\ \midrule
EchoCLIP probe & native & 5.97 & +7.75 [+5.47, +9.98] & $-$1.64 [$-$3.26, $-$0.10] & $-$2.41 [$-$2.86, $-$1.96] \\
 & cycle & 5.96 & +8.19 [+5.91, +10.46] & $-$1.37 [$-$2.93, +0.12] & $-$2.40 [$-$2.86, $-$1.93] \\
 & sparse & 5.95 & +7.94 [+5.71, +10.18] & $-$1.47 [$-$3.02, +0.02] & $-$2.37 [$-$2.83, $-$1.92] \\ \midrule
EchoFM probe & native & 6.44 & +4.58 [+2.51, +6.64] & $-$3.09 [$-$4.71, $-$1.50] & $-$2.58 [$-$3.04, $-$2.11] \\
 & cycle & 9.40 & \multicolumn{3}{c}{n/a (worse than constant)} \\
 & sparse & 7.78 & +5.49 [+3.09, +8.01] & $-$2.91 [$-$4.83, $-$1.07] & $-$2.89 [$-$3.49, $-$2.33] \\
\bottomrule

\end{tabular}
\end{table*}

\begin{table*}[t]
\centering\scriptsize\setlength\tabcolsep{4pt}
\caption{Frame transforms at each readout's primary sampling (exploratory): within-band contrasts and raw size
slope (not gain-corrected) in EF points with 95\% bootstrap intervals. n/a: MAE above a constant predictor
(\ConstMAE).}
\label{tab:transforms}
\begin{tabular}{llcccc}
\toprule
Readout & Frames & MAE & Reduced EF: ND $-$ D & Preserved EF: D $-$ ND & Size slope \\
\midrule
PanEcho head (native) & orig & 5.58 & +5.45 [+2.80, +8.02] & $-$2.31 [$-$4.31, $-$0.45] & $-$3.13 [$-$3.61, $-$2.65] \\
 & reverse & 6.25 & +4.42 [+1.61, +7.18] & $-$2.38 [$-$4.20, $-$0.59] & $-$3.59 [$-$4.07, $-$3.09] \\
 & shuffle & 6.88 & +6.06 [+4.00, +8.12] & $-$3.22 [$-$5.42, $-$1.15] & $-$3.97 [$-$4.44, $-$3.49] \\
 & single & 7.92 & $-$2.48 [$-$4.33, $-$0.64] & +2.28 [+0.97, +3.57] & $-$1.09 [$-$1.31, $-$0.86] \\ \midrule
EchoPrime retrieval (cycle) & orig & 6.06 & $-$1.07 [$-$3.21, +1.16] & +0.70 [$-$0.35, +1.81] & $-$1.35 [$-$1.68, $-$1.03] \\
 & reverse & 6.85 & $-$1.63 [$-$4.11, +0.91] & $-$0.06 [$-$1.54, +1.36] & $-$2.21 [$-$2.62, $-$1.81] \\
 & shuffle & 5.94 & +3.57 [+1.14, +5.96] & $-$0.71 [$-$2.22, +0.74] & $-$2.58 [$-$2.99, $-$2.18] \\
 & single & 10.11 & \multicolumn{3}{c}{n/a (worse than constant)} \\ \midrule
EchoCLIP zero-shot (recal.) (native) & orig & 6.98 & +6.22 [+3.90, +8.61] & +0.57 [$-$0.84, +1.96] & $-$2.60 [$-$3.02, $-$2.18] \\
 & reverse & 6.98 & +6.22 [+3.86, +8.56] & +0.57 [$-$0.82, +1.98] & $-$2.60 [$-$3.02, $-$2.17] \\
 & shuffle & 6.98 & +6.22 [+3.83, +8.62] & +0.57 [$-$0.82, +1.98] & $-$2.60 [$-$3.01, $-$2.17] \\
 & single & 7.03 & +6.30 [+3.92, +8.68] & +0.65 [$-$0.73, +1.99] & $-$2.58 [$-$2.99, $-$2.16] \\ \midrule
PanEcho probe (native) & orig & 5.20 & +5.52 [+3.38, +7.66] & $-$2.11 [$-$3.90, $-$0.40] & $-$2.80 [$-$3.28, $-$2.34] \\
 & reverse & 6.42 & +4.13 [+1.83, +6.44] & $-$2.85 [$-$4.62, $-$1.10] & $-$3.53 [$-$4.01, $-$3.06] \\
 & shuffle & 8.39 & +5.18 [+3.08, +7.29] & $-$3.79 [$-$6.12, $-$1.50] & $-$4.04 [$-$4.55, $-$3.54] \\
 & single & 7.77 & +0.66 [$-$1.41, +2.73] & +1.23 [$-$0.32, +2.70] & $-$1.94 [$-$2.28, $-$1.62] \\ \midrule
EchoPrime probe (native) & orig & 6.06 & +7.18 [+4.97, +9.35] & $-$2.57 [$-$4.48, $-$0.77] & $-$3.50 [$-$3.93, $-$3.06] \\
 & reverse & 7.13 & +6.41 [+4.03, +8.72] & $-$2.34 [$-$4.19, $-$0.59] & $-$3.87 [$-$4.33, $-$3.39] \\
 & shuffle & 21.43 & \multicolumn{3}{c}{n/a (worse than constant)} \\
 & single & 9.08 & $-$3.21 [$-$5.14, $-$1.24] & +1.91 [+0.57, +3.23] & $-$1.33 [$-$1.62, $-$1.05] \\ \midrule
EchoCLIP probe (native) & orig & 5.97 & +7.75 [+5.48, +10.01] & $-$1.64 [$-$3.22, $-$0.10] & $-$3.51 [$-$3.93, $-$3.08] \\
 & reverse & 5.97 & +7.75 [+5.52, +10.04] & $-$1.64 [$-$3.23, $-$0.08] & $-$3.51 [$-$3.94, $-$3.09] \\
 & shuffle & 5.97 & +7.75 [+5.45, +10.02] & $-$1.64 [$-$3.26, $-$0.12] & $-$3.51 [$-$3.93, $-$3.08] \\
 & single & 6.06 & +7.64 [+5.28, +9.98] & $-$2.00 [$-$3.65, $-$0.36] & $-$3.52 [$-$3.98, $-$3.08] \\ \midrule
EchoFM probe (native) & orig & 6.44 & +4.58 [+2.53, +6.73] & $-$3.09 [$-$4.73, $-$1.53] & $-$3.58 [$-$4.01, $-$3.16] \\
 & reverse & 6.66 & +4.40 [+2.27, +6.56] & $-$2.99 [$-$4.76, $-$1.29] & $-$3.71 [$-$4.16, $-$3.27] \\
 & shuffle & 7.72 & +3.57 [+1.25, +5.94] & $-$2.41 [$-$4.32, $-$0.54] & $-$4.14 [$-$4.64, $-$3.66] \\
 & single & 33.66 & \multicolumn{3}{c}{n/a (worse than constant)} \\
\bottomrule

\end{tabular}
\end{table*}

\paragraph{Other preregistered exploratory analyses.} With quantile cuts (TRAIN EDV median \QuantND\,mL and 75th
percentile \QuantD\,mL), PanEcho's within-band contrasts are \QuantRed{} (reduced) and \QuantPres{} (preserved).
The gap between PanEcho's EF head and the EF implied by its LVEDV and LVESV heads is larger in decoupled than in coupled
cells by \CFour{} points [\CFourLo, \CFourHi], an order of magnitude smaller than the within-band contrasts. Mean absolute changes of PanEcho's EF under
reversal and shuffling are \PanechoMeanAbsReverse{} and \PanechoMeanAbsShuffle{} points. A size-only predictor
(non-increasing isotonic fit of EF on EDV, fitted on TRAIN) has mean signed errors of \FloorNDR{} and \FloorDP{} points in the two
decoupled cells, far larger than any model's.

\begin{table}[t]
\centering\scriptsize\setlength\tabcolsep{3pt}
\caption{Simulated label-noise slope $N$ of a perfect predictor on the evaluation labels (100 replicates; Monte
Carlo SD in brackets). EDV, ESV: relative SD per reading; EF SD: implied EF label noise. Plausible: implied EF noise SD between 3.5 and 6.0 points.}
\label{tab:noise}
\begin{tabular}{cccccc}
\toprule
EDV & ESV & Corr. & EF SD & $N$ & Plausible \\
\midrule
0.05 & 0.08 & 0.2 & 3.95 & $-$1.43 (0.12) & yes \\
0.05 & 0.08 & 0.4 & 3.48 & $-$1.08 (0.12) & no \\
0.05 & 0.08 & 0.6 & 2.96 & $-$0.70 (0.09) & no \\
0.07 & 0.11 & 0.2 & 5.49 & $-$2.41 (0.15) & yes \\
0.07 & 0.11 & 0.4 & 4.82 & $-$1.87 (0.15) & yes \\
0.07 & 0.11 & 0.6 & 4.07 & $-$1.26 (0.15) & yes \\
0.09 & 0.14 & 0.2 & 7.06 & $-$3.37 (0.19) & no \\
0.09 & 0.14 & 0.4 & 6.19 & $-$2.68 (0.15) & no \\
0.09 & 0.14 & 0.6 & 5.20 & $-$1.86 (0.14) & yes \\
\bottomrule

\end{tabular}
\end{table}

\paragraph{EchoNet-Pediatric.} At its registered sampling, only \PedNInterpreted{} of \PedNReadouts{} readouts beats the
constant predictor (MAE \PedConstMAE; Table~\ref{tab:pediatric}): EchoPrime's retrieval output, which also showed the least size
reliance on Dynamic. Every other readout, including PanEcho's EF head, is less accurate than the label mean on
children and is not interpreted; we did not register other samplings or a recalibration on Pediatric, so this
does not show that these models cannot rank EF in children. EchoPrime retrieval's slope on BSA is \PedEchoprimeRetrievalBsa{} points per
doubling [\PedEchoprimeRetrievalBsaLo, \PedEchoprimeRetrievalBsaHi], so the registered criterion for replication
is not met. On apparent size its slope is \PedEchoprimeRetrievalApp{}
[\PedEchoprimeRetrievalAppLo, \PedEchoprimeRetrievalAppHi], the sign that shared tracing noise alone produces, as
on Dynamic. Shuffling the frames changes its BSA slope by \PedEchoprimeRetrievalShuf{}
[\PedEchoprimeRetrievalShufLo, \PedEchoprimeRetrievalShufHi], but the shuffled readout is itself less accurate
than the constant predictor, so we do not interpret this change. BSA and apparent
size correlate at only \PedCorrBsaApparent{} across videos, so pixel size on these images is not a proxy for body
size.

\begin{table*}[t]
\centering\small\setlength\tabcolsep{5pt}
\caption{EchoNet-Pediatric, exploratory (\PedNKept{} videos; all readouts fitted on EchoNet-Dynamic TRAIN, each at its registered sampling). Slopes in EF points
per doubling with 95\% patient-level intervals. BSA: body surface area (primary). App.: apparent A4C size in pixels
(secondary, shares tracing noise with the label). Shuf.: shuffled minus original BSA slope, shown for completeness and not interpreted, because the shuffled
EchoPrime readout is less accurate than the constant. App.\ uses the \PedNApparent{} videos with a usable tracing.
n/a: MAE above the constant predictor (\PedConstMAE), not interpreted.}
\label{tab:pediatric}
\begin{tabular}{llcccc}
\toprule
Readout & Samp. & MAE & BSA & App. & Shuf. \\
\midrule
PanEcho head & native & 6.97 & n/a & n/a & n/a \\
EchoPrime retrieval & cycle & 5.77 & +0.05 [$-$0.22, +0.31] & $-$0.51 [$-$0.69, $-$0.31] & $-$0.47 [$-$0.68, $-$0.25] \\
EchoCLIP zero-shot (recal.) & native & 13.10 & n/a & n/a & n/a \\
PanEcho probe & native & 7.75 & n/a & n/a & n/a \\
EchoPrime probe & native & 9.45 & n/a & n/a & n/a \\
EchoCLIP probe & native & 8.27 & n/a & n/a & n/a \\
EchoFM probe & native & 13.86 & n/a & n/a & n/a \\
\bottomrule

\end{tabular}
\end{table*}

\section{Limitations}
The label-noise correction depends on inter-observer figures from other cohorts, most of them biplane, on an
assumed error correlation that no study reports, and on a linear gain model; the absolute excess slopes carry that
uncertainty, while comparisons within a readout depend on it much less. Dilation uses absolute volumes because body
size and sex are not available. All results come from the apical four-chamber view and, apart from the Pediatric replication, from one dataset;
on children only one readout could be interpreted, so the replication neither confirms nor rules out size
reliance in the others. BSA measures body size, not ventricular dilation, and in children it tracks age, so a null
BSA slope does not test reliance on chamber size visible in the image. PanEcho, EchoPrime and EchoCLIP
were trained elsewhere, so their errors also reflect dataset shift; EchoFM saw these videos during pretraining. The
probes are linear and fitted on the native condition only. The hypotheses were chosen after seeing TRAIN results,
only the PanEcho analysis was preregistered, and its thresholds did not anticipate the label-noise term.
EchoPrime's primary sampling and the exclusion rule were chosen after seeing evaluation-set accuracy, and the
excess depends on frame sampling (Table~\ref{tab:sampling}). EchoPrime's candidate library cannot be checked for
overlap with EchoNet-Dynamic. The excess is an association of error with EDV at fixed labelled EF; it may include
other static cues that track size, non-linear shrinkage, or size-dependent tracing bias, and the gain is itself
estimated with error, whose effect on the excess we did not simulate. This is a
retrospective benchmark study with no clinical claim.

\section{Conclusion}
On EchoNet-Dynamic, at a fixed labelled EF, all seven readouts we tested assign lower EF to larger ventricles. Part of that slope is what
manual tracing noise in the labels produces on its own; in exploratory analyses with a gain-adjusted correction, PanEcho and linear probes
on all four models' embeddings keep an excess of \PanechoProbeExcess{} to \EchofmProbeExcess{} EF points per
doubling of EDV at native sampling, smaller or absent for some readouts at cycle sampling and larger for others at sparse sampling, and it grows in order-sensitive readouts when
frame order is scrambled. EchoPrime's retrieval output shows less than the other readouts at their primary sampling,
although a probe shows that its encoder encodes size too. In an exploratory analysis on children, where it alone
beats a constant predictor at its registered sampling, its error shows no detectable slope on body surface area,
which measures body rather than chamber size; its slope on apparent image size, which shares label noise, is
\PedEchoprimeRetrievalApp{} [\PedEchoprimeRetrievalAppLo, \PedEchoprimeRetrievalAppHi] points per doubling. As a benchmark diagnostic, EF evaluations should report error
stratified by ventricular size at fixed EF and model the label-noise term explicitly, since a size-blind perfect
predictor would, in the central noise setting, already meet the preregistered slope threshold.

\acks{The author conceived the study, designed and preregistered the analyses, made every analysis and reporting
decision, decided every claim, and read and revised every paragraph of the manuscript; the author takes full
responsibility for its content. AI tools were used under the author's supervision within the author's research
workflow: an AI coding assistant implemented the analysis code and produced initial drafts of
text that the author revised, and large language models from several providers served as
independent pre-submission reviewers whose comments the author assessed. All reported numbers are generated by script
from saved run outputs, every reference was checked against its source, and no AI tool generated or altered
experimental data.

This work received no external funding.}

\ethics{Both datasets were collected at Stanford with approval of the Stanford University Institutional Review
Board~\citep{ouyang2020echonet,reddy2023pediatric} and released de-identified. We accessed them under Stanford's
research-use agreements, which prohibit re-identification and redistribution. This secondary analysis involved no
contact with patients and no new data collection.}

\coi{The author declares no conflicts of interest.}

\data{EchoNet-Dynamic~\citep{ouyang2020echonetdata} and EchoNet-Pediatric~\citep{reddy2023pediatric} are available from
Stanford AIMI under their research-use agreements; we do not redistribute videos, labels or per-video predictions. Analysis code, the preregistration and aggregate results
are at \coderepo. Per-run SHA-256 hashes of the predictions, model revisions, seeds and hardware are recorded
there. Readers with access to the datasets regenerate the predictions with the released inference scripts, the
public model weights at the pinned revisions and EchoPrime's public candidate library, and check them against these
hashes; \texttt{scripts/build\_paper\_assets.py} then regenerates every EchoNet-Dynamic number,
recomputes the preregistered test with its frozen seed and checks it against the stored output, and
\texttt{scripts/pediatric\_assets.py} regenerates the EchoNet-Pediatric numbers.}

\bibliography{references}
\end{document}